%% file: icml2027.tex
\documentclass{article}
\usepackage[T1]{fontenc}

\usepackage{microtype}
\usepackage{graphicx}
\usepackage{subcaption}
\usepackage{stfloats} % Allow Table 1 at the top of the page where Experiments begins.
\usepackage{booktabs} % for professional tables
\usepackage{tabularx}

\usepackage{hyperref}

\usepackage[accepted]{icml2027}

\makeatletter
\renewcommand{\Notice@String}{}
\makeatother
\ifdefined\hypersetup
  \hypersetup{pdfsubject={}}
\fi

\newcommand{\correspondingemails}{\{zszheng,~harwath\}@utexas.edu}
\makeatletter
\let\icml@origauthor\icmlauthor
\renewcommand{\icmlauthor}[2]{%
  \ificmlshowauthors
    \mbox{\bf #1}\@for\theaffil:=#2\do{\@pa{\theaffil}} \addtofullauthorlist{#1}%
  \else
    \icml@origauthor{#1}{#2}%
  \fi
}
\newcommand{\printAffiliationsBelowAuthors}{%
  \global\icml@noticeprintedtrue % silence the style file's missing-footnote warning
  \par\vskip 0.08in
  {\centering
    \setcounter{@affilnum}{1}%
    \@whilenum\value{@affilnum}<\numexpr\value{@affiliationcounter}+1\relax\do{%
      \ifnum\value{@affilnum}>1 \qquad\fi
      \mbox{\textsuperscript{\arabic{@affilnum}}\csname @affilname\the\value{@affilnum}\endcsname}%
      \stepcounter{@affilnum}%
    }\par
    \ificmlshowauthors
      \vskip 0.06in
      {\small\texttt{\correspondingemails}\par}%
    \fi
  }%
}
\makeatother

\usepackage{amsmath}
\usepackage{amssymb}
\usepackage{mathtools}
\usepackage{amsthm}

\hypersetup{colorlinks=true,citecolor=brown,urlcolor=gray}

\usepackage[capitalize,noabbrev]{cleveref}

\theoremstyle{plain}

\theoremstyle{definition}

\theoremstyle{remark}

\usepackage[textsize=tiny]{todonotes}

\icmltitlerunning{SpeechScript: Text-to-Speech as Program Generation}

\begin{document}

\twocolumn[
  \icmltitle{SpeechScript: Text-to-Speech as Program Generation}

  % the [accepted] option to the icml2027 package.


  \icmlsetsymbol{equal}{*}

  \begin{icmlauthorlist}
    \icmlauthor{Zhisheng Zheng}{ut}
    \icmlauthor{Yi-Jen Shih}{ut}
    \icmlauthor{Puyuan Peng}{meta}
    \icmlauthor{Haohe Liu}{meta}
    \icmlauthor{Abdelrahman Mohamed}{meta}
    \icmlauthor{David Harwath}{ut}
  \end{icmlauthorlist}

  \icmlaffiliation{ut}{The University of Texas at Austin}
  \icmlaffiliation{meta}{FAIR, Meta Superintelligence Labs}
  \icmlcorrespondingauthor{Zhisheng Zheng, David Harwath}{\correspondingemails}

  \printAffiliationsBelowAuthors

  \icmlkeywords{Text-to-Speech, Program Generation}

  % Group the full-width figure so its optional arguments stay inside \twocolumn.
  \vskip 0.16in
  {\begin{minipage}{\textwidth}
    \centering
    \captionsetup{type=figure}
    \includegraphics[width=\linewidth]{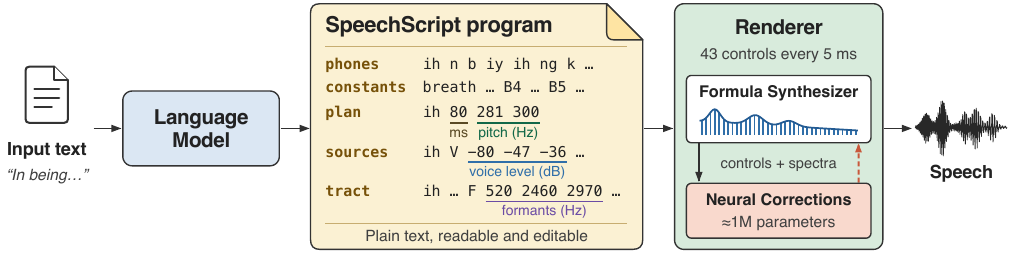}
    \caption{\textbf{Overview of SpeechScript.} Given a sentence, a text-only language model writes a human-readable program using its original vocabulary, without introducing additional speech tokens. The program explicitly specifies phone durations, pitch, source levels, and formant frequencies. A differentiable source--filter renderer executes the program to synthesize speech. Users can directly edit these acoustic parameters and re-render speech without running the language model again.}
    \label{fig:architecture}
  \end{minipage}}
  \par\vskip 0.18in
]

% Affiliations and correspondence are printed in the title block above, so the
% standard first-page footnote is disabled:
% \printAffiliationsAndNotice{}

\begin{abstract}
We present \textbf{SpeechScript}, which casts text-to-speech synthesis as program generation.
Our approach separates the acoustic properties that a language model must predict from those that a synthesizer can compute.
Using only its original vocabulary, a 0.8B-parameter text-only language model writes a human-readable program with interpretable acoustic controls.
The model first plans the timing and pitch of the entire utterance, then specifies source levels and formant frequencies for each phone.
A differentiable source--filter renderer with about 1M learned parameters derives the harmonic structure of voiced speech from these controls and synthesizes the waveform.
Users can directly edit any control, from pause durations to vowel formants, and re-render speech without rerunning the language model.
We fit programs to recordings by backpropagating through the renderer and fine-tune the language model on the resulting transcript--program pairs.
On the LJSpeech test set, SpeechScript achieves a word error rate of 1.34\%, compared with 2.47\% for F5-TTS and 5.22\% for VoiceCraft.
It also matches or exceeds both baselines in speaker similarity and predicted naturalness.
Our project page is available at \href{https://zhishengzheng.com/speechscript}{\textcolor{brown}{https://zhishengzheng.com/speechscript}}.
\end{abstract}

\input{sections/introduction}
\input{sections/method}
\input{sections/experiment}

\section{Conclusion}
\label{sec:conclusion}
\textbf{SpeechScript} demonstrates that a text-only language model can learn to synthesize speech by writing executable programs in its existing vocabulary. The model predicts how pitch, source levels, and vocal tract resonances evolve over time, while a source--filter renderer computes the resulting harmonic structure. On the LJSpeech test set, SpeechScript achieves a lower word error rate and higher predicted naturalness than both F5-TTS and VoiceCraft, while retaining explicit control over the acoustic properties of speech. By fitting programs to recordings through the same renderer that executes them, we show how a classical model of speech production can inform both how speech is synthesized and what a language model learns to predict from text.

\section*{Acknowledgements}
We thank Yusong Zhu for brainstorming with us.

% \clearpage
% Reset the column height after the last page of full-width floats.
% \twocolumn

\bibliography{references}
\bibliographystyle{icml2027}

\onecolumn
\appendix
\input{sections/appendix}

\end{document}

%% file: sections/introduction.tex
\section{Introduction}
\label{sec:introduction}

Text-to-speech (TTS) systems differ in what they predict from text.
Many use diffusion~\citep{popov2021grad,huang2022prodiff} or flow matching~\citep{mehta2024matcha,chen2025f5} to generate a mel spectrogram, which a vocoder converts into a waveform.
Others use autoregressive language models to predict sequences of discrete tokens from a neural audio codec~\citep{wang2023neural,peng2024voicecraft}.
The choice of representation determines which properties of the signal the model must predict and which the synthesizer can compute.

Consider, for example, a vowel spoken with rising pitch.
In a spectrogram, each resolved harmonic traces its own upward curve.
A classical formant synthesizer~\citep{klatt1987review} can compute the frequencies of all these harmonics from a single pitch contour.
The resonances of the vocal tract, known as formants, shape the relative amplitudes of the harmonics~\citep{fant1960acoustic}.
Even three sinusoids that track the first three formants of a spoken sentence can convey enough information for listeners to recognize words~\citep{remez1981speech}.
If a model predicts how pitch, source levels, and formant frequencies vary over time, the synthesizer can compute the harmonic spectrum from these controls.

Recent work has explored how language models can describe the spectral content of speech in code.
In SpectroBench, \citet{chu2026spectrobench} asked language models to write Python programs that draw spectrograms of spoken words and phrases.
\citet{pan2026audiogram} recovered intelligible speech from spectrograms generated this way by GPT-6.3 Astra~\citep{openai2026astra} and Gemini~4 Neon~\citep{google2026neon}.
Qwen-SVG~\citep{zhang2026qwensvg} uses CodeAudio to describe short windows of audio in terms of cosine coefficients, gains, and band energies.

% Let the paragraphs share the extra space when the columns are justified.
\begingroup
\addtolength{\parskip}{0pt plus 2pt}
These approaches raise a natural question for TTS: can a text-only large language model (LLM) generate speech by writing a human-readable program that explicitly specifies the acoustic parameters of speech production?

We introduce \textbf{SpeechScript}, which casts TTS as \textbf{program generation}.
Given a sentence, the LLM uses only its \emph{original vocabulary} to write a program that specifies phone durations, pitch contours, source levels, and formant frequencies.
It plans the timing and pitch of the entire utterance before specifying the sound sources for the first phone.

For a vowel with rising pitch, the LLM might write \mbox{\texttt{ih 80 281 300}}.
This line assigns the vowel \texttt{ih} a duration of 80~ms and two pitch samples, 281 and 300~Hz.
The duration also constrains the rest of the program.
At one sample every 10~ms, the voice level track for this vowel must contain eight samples.
Once the LLM specifies which sources are active, the grammar determines which spectral parameters it must supply.
A source--filter renderer executes the program to synthesize speech without access to the input text. To train the LLM to write such programs, we start with a standard TTS corpus of paired transcripts and recordings.
For each recording, we infer a program that could have produced it.

We solve this inverse problem using the same renderer, drawing on differentiable digital signal processing~\citep{engel2020ddsp}.
With phone alignments and pitch estimates held fixed, we fit the remaining acoustic controls to each recording by backpropagating a reconstruction loss through the renderer. We then fine-tune a 0.8B-parameter LLM on the resulting transcript--program pairs without adding any speech tokens.
On LJSpeech, SpeechScript synthesizes speech from text alone with a word error rate of 1.34\%.

Our contributions are summarized below:
\setlength{\parskip}{0pt} % Use the list's own spacing below the lead-in.
\begin{enumerate}
    \interlinepenalty=1000 % Prefer to keep each contribution in one column.
    \item \textbf{Speech as program generation.} To our knowledge, we are the \textbf{first} to train a text-only LLM on executable, phone-aligned source--filter programs fitted to speech recordings. A unified grammar constrains all acoustic tracks to follow the same phone sequence and timing plan, even when their sampling rates differ.

    \item \textbf{Differentiable rendering.} We combine a formula-based source--filter synthesizer with a compact neural network of \textbf{about 1M parameters}. The network refines the harmonic and noise spectra, substantially improving reconstruction quality while preserving explicit control over pitch and formant frequencies.

    \item \textbf{Speech editing.} Our human-readable programs link words and phones to their durations, pitch contours, source levels, and formant frequencies. Users can directly edit these acoustic parameters and re-render speech \textbf{without running the language model again}.
\end{enumerate}
\endgroup

%% file: sections/method.tex
\section{SpeechScript}
\label{sec:method}

\subsection{Overview}
\label{sec:problem}

Given a prompt $\xi$ containing a sentence and formatting instructions, a text-only language model $\pi_\theta$ writes a SpeechScript program $\widehat p$ (\cref{fig:architecture}).
The model specifies the phones, their durations, and the trajectories of acoustic controls such as pitch, source levels, and formant frequencies.
A grammar $\mathcal G$ uses the durations and source activity to determine which samples the model must supply.

A deterministic mapping $E$ converts the sparse, multi-rate program into a uniform 5\,ms sequence of 43 controls per frame, interpolating the 32 time-varying tracks onto a common grid and broadcasting the 11 utterance-wide constants.
The differentiable \emph{renderer} $\mathcal R_\eta$ computes a harmonic signal and filtered noise from these controls and white noise $w$.
It refines both components with about 1M learned parameters $\eta$ and sums them.
The resulting program and waveform are
\begin{equation}
  \widehat p=\operatorname{Decode}_{\mathcal G}(\pi_\theta,\xi),
  \qquad
  \widetilde x=\mathcal R_\eta\bigl(E(\widehat p),w\bigr).
  \label{ss:execute}
\end{equation}

\subsection{SpeechScript Program Representation}
\label{sec:representation}

\begin{figure*}[t]
    \centering
    \includegraphics[width=\linewidth]{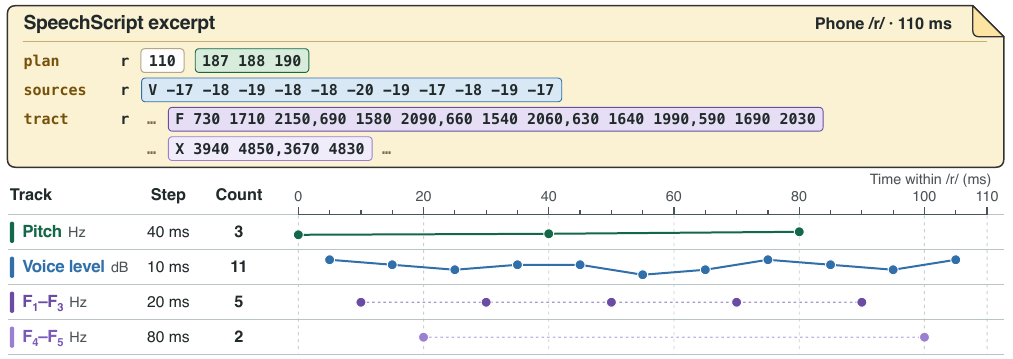}
    \caption{\textbf{One phone in a SpeechScript program.} Each colored dot marks a pitch value, a voice level, an $F_1$--$F_3$ triplet, or an $F_4,F_5$ pair. Time zero marks the onset of this mid-utterance /r/. The sampling grids continue across phone boundaries.}
    \label{fig:program}
\end{figure*}

A SpeechScript program has five blocks.
The \texttt{phones} block lists phones and pauses, while \texttt{constants} stores 11 utterance-wide values.
The remaining blocks share the phone sequence.
Both \texttt{phones} and \texttt{plan} retain input words as labels (e.g., \mbox{\texttt{> There}}) and preserve punctuation, and \texttt{plan} summarizes utterance and phrase prosody.
\Cref{fig:architecture,fig:program} omit these annotations for brevity.
For each phone, \texttt{plan} gives its duration and pitch samples.
Phone durations set the sampling positions on each track.
The \texttt{sources} block lists voicing, aspiration, and frication levels in dB or marks them as off.
Source activity determines which pulse shape, resonance, and spectral gain samples appear in \texttt{tract}.
Appendix~\ref{app:fields} shows the complete SpeechScript program for the word \emph{There} and defines each acoustic control.

\paragraph{A shared time axis.}
Each track has a sampling interval of 10, 20, 40, or 80\,ms.
Its grid starts half an interval into the utterance and continues across phone boundaries.
Each row covers the grid points within its phone.

In \cref{fig:program}, the \texttt{plan} row \mbox{\texttt{r 110 187 188 190}} gives /r/ a duration of 110\,ms and three pitch samples in Hz.
This phone has eleven voice levels (\texttt{V}) in \texttt{sources} because we sample voice level every 10\,ms and pitch every 40\,ms.

\paragraph{Expansion to acoustic controls.}
On the renderer's 5\,ms grid, this /r/ spans 22 frames.
The interpolation rule depends on the track.
For instance, $E$ interpolates pitch in log frequency and source levels in linear amplitude.
We denote the resulting sequence of control vectors for program $p$ by $\mathbf c=E(p)$.

We omit spectral samples that contribute only to frames where the corresponding sources are inactive (Appendix~\ref{sec:sparsification}).
For example, formants shape voice and aspiration, while frication bypasses the vocal tract.
Since interpolation crosses phone boundaries, a formant sample inside a fricative can still shape a neighboring vowel.

\subsection{Differentiable Speech Synthesizer}
\label{sec:renderer}

\begin{figure*}[t]
    \centering
    \includegraphics[width=\linewidth]{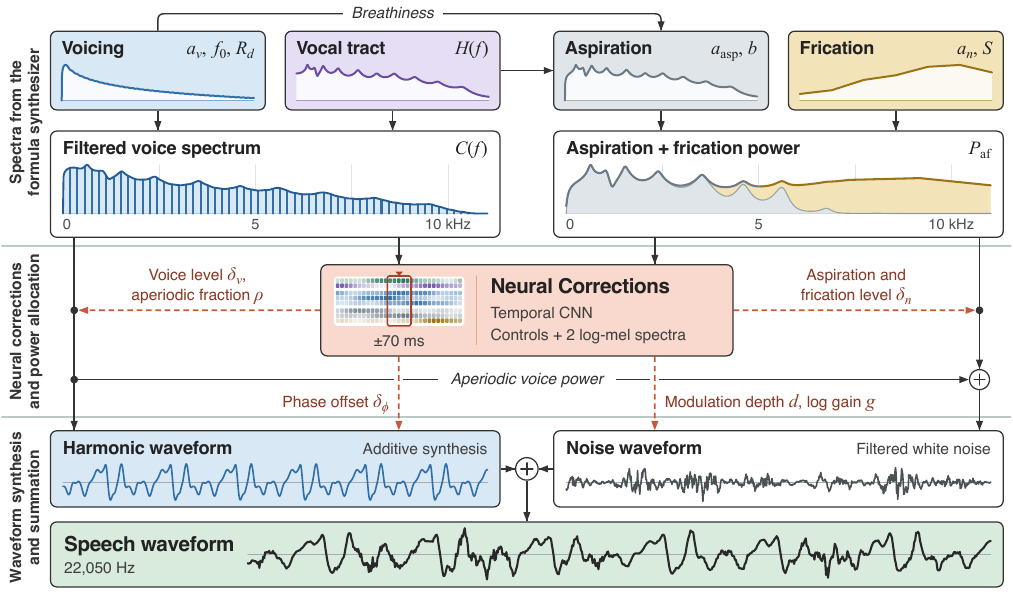}
    \caption{\textbf{Program execution in the renderer.} The solid paths synthesize harmonics and filtered noise. The dashed paths show the corrections predicted by the temporal convolutional network (CNN). The CNN receives the acoustic controls directly, except those of the four higher resonances, which contribute only through the vocal tract response $H(f)$. The program sets the oscillator frequencies and tract poles. Frication follows a separate spectral path.}
    \label{fig:acoustic-rendering}
\end{figure*}

The renderer sums a harmonic signal and filtered noise to produce speech at $f_s=22{,}050$\,Hz (\cref{fig:acoustic-rendering}).
The \emph{formula synthesizer} $\mathcal R_0$ computes both signals from $\mathbf c$ and white noise $w$ without learned parameters.
The full renderer $\mathcal R_\eta$ adjusts amplitudes, phase offsets, and noise power while preserving the oscillator frequencies and vocal tract poles set by the program.

\subsubsection{Formula Synthesizer}
\label{sec:formula-synth}

\paragraph{Vocal tract.}
In each frame, the vocal tract response $H(f)$ combines five formants and four higher resonances, where $f$ denotes frequency in Hz.
We model each resonance $j$ with a filter $R_j(f)$.
Its center frequency $F_j$ and bandwidth $B_j$ determine a complex pole $p_j=\exp[(-\pi B_j+2\pi\mathrm i F_j)/f_s]$ and its conjugate $\bar p_j$.
A nasal pole $R_{\rm np}$ and zero $1/R_{\rm nz}$ add a peak and a dip, and eight equalizers $Q_\ell$ adjust spectral levels.
With $z=e^{2\pi\mathrm i f/f_s}$, the individual and combined responses are
\begin{equation}
  \begin{aligned}
    R_j(f)&=\frac{|1-p_j|^2}
      {(1-p_j z^{-1})(1-\bar p_j z^{-1})},\\
    H(f)&=\frac{R_{\rm np}(f)}{R_{\rm nz}(f)}
      \prod_{j=1}^{9}R_j(f)\prod_{\ell=1}^{8}Q_\ell(f).
  \end{aligned}
  \label{ss:tract}
\end{equation}
Increasing $F_j$ shifts the resonance upward, while increasing $B_j$ broadens it.
The nasal peak and dip cancel when their frequencies and bandwidths coincide.

\paragraph{Glottal source.}
The pitch $f_0$ from \texttt{plan} sets the harmonic spacing.
For example, the first pitch sample in \cref{fig:program} places the first three harmonics at 187, 374, and 561\,Hz.
The pulse shape parameter $R_d$ controls the spectrum $G_{\rm LF}$ of the Liljencrants--Fant glottal flow derivative~\citep{fant1995lf}.
With subscript $k$ denoting evaluation at $f_k=kf_0$, the spectrum after vocal tract filtering and its harmonic samples are
\begin{equation}
  \begin{aligned}
    C(f)&=G_{\rm LF}(f/f_0;R_d)\,H(f),\\
    C_k&=C(kf_0)=G_{\rm LF}(k;R_d)\,H(kf_0).
  \end{aligned}
  \label{ss:spectrum}
\end{equation}
At fixed $R_d$, changing $f_0$ shifts the frequencies at which the harmonics sample $H(f)$ while leaving the glottal coefficients $G_{\rm LF}(k;R_d)$ unchanged.

\paragraph{Harmonic signal.}
The formula synthesizer assigns a fraction $q(f)=[1+(f/f_c)^6]^{-1}$ of voice power to harmonics and the rest to noise, with $f_c=4$\,kHz.
Let $a_v$ be the linear amplitude encoded by \texttt{V} and $t_N(f)$ a taper near the Nyquist frequency.
With $q_k=q(kf_0)$ and $t_{N,k}=t_N(kf_0)$, the amplitude $A_k$ and phase offset $\theta_k$ of harmonic $k$ are
\begin{equation}
  A_k=a_v|C_k|\,t_{N,k}\sqrt{q_k},
  \qquad \theta_k=\arg C_k.
  \label{ss:analytic}
\end{equation}
We interpolate $f_0$, $A_k$, and the unwrapped offsets $\theta_k$ from frames to audio samples. We use $K$ harmonic oscillators whose common fundamental phase $\phi$ accumulates across phone boundaries. At sample $n$, the phase and harmonic signal $v$ are
\begin{equation}
  \begin{aligned}
    \phi[n]&=\frac{2\pi}{f_s}\sum_{m=0}^{n} f_0[m],\\
    v[n]&=-\sum_{k=1}^{K} A_k[n]\cos\!\big(k\phi[n]+\theta_k[n]\big).
  \end{aligned}
  \label{ss:osc}
\end{equation}
The negative sign matches the polarity of the training recordings.

\paragraph{Noise signal.}
The noise signal combines the remaining fraction $1-q(f)$ of voice power with aspiration, breath noise, and frication.
Let $P_v$ denote the power gain of a fully aperiodic voice and $P_{\rm af}$ the combined power gain of the other three sources.

Aspiration and breath noise enter the vocal tract together with amplitudes $a_{\rm asp}$ and $b\,a_v$, respectively, where $b$ is the linear breathiness ratio.
A factor $U(f)$ attenuates low frequencies on this path.
Frication bypasses the tract and has amplitude $a_n$ and a seven-band power spectrum $S(f)$ with mean $\bar S$ over frequency.
Omitting the frequency argument, we write the total noise power gain $P$ as
\begin{equation}
  \begin{aligned}
    P_{\rm af}&=(a_{\rm asp}+b\,a_v)^2 |H|^2 U+a_n^2 S/\bar S,\\
    P_v&=\mathbf 1\{f\ge f_0\}\frac{f_s}{4f_0}a_v^2 |C|^2,\\
    P&=P_{\rm af}+(1-q)P_v.
  \end{aligned}
  \label{ss:power}
\end{equation}
We filter white noise $w$ with amplitude response $\sqrt P$ to obtain the noise signal $\mathcal N(P,w)$ (Appendix~\ref{app:dsp}).
The formula synthesizer returns $\mathcal R_0(\mathbf c,w)=v+\mathcal N(P,w)$.

\subsubsection{Neural Corrections}
\label{sec:neural-corrections}

In $\mathcal R_0$, the harmonic fraction $q(f)$ is fixed across frames and equals one half at 4\,kHz.
To adapt this split and the spectra to the surrounding speech, we use a temporal convolutional network (CNN) with about \textbf{1M} parameters and 70\,ms of context on either side of each frame.
The CNN receives 35 of the 43 controls directly.
The other eight describe the four higher resonances and enter only through $H(f)$.
We also compute two log-mel spectra from the controls as inputs to the CNN, one for voice and one for aspiration and frication combined.
The CNN takes no text, phone labels, or explicit speaker conditioning as input.

\begin{figure*}[t]
    \centering
    \includegraphics[width=0.92\linewidth]{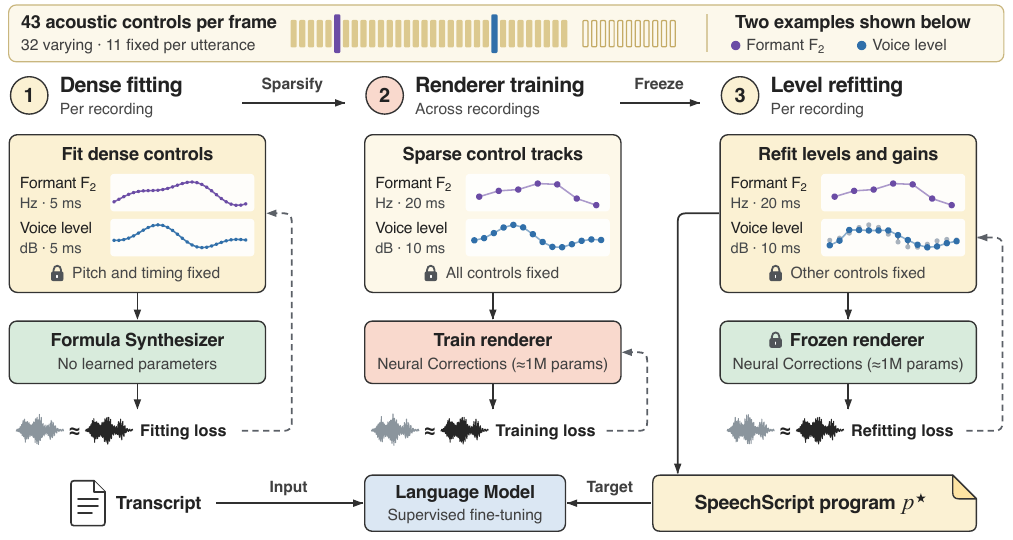}
    \caption{\textbf{From speech recordings to executable programs.} We fit acoustic controls on a 5\,ms grid, then resample the tracks at the rates used in SpeechScript to train a shared renderer. With the renderer frozen, we refit source levels, breathiness, and spectral gains for each recording. The resulting program $p^\star$ serves as the language model's training target for the corresponding transcript. In this example, refitting adjusts the voice levels while keeping $F_2$ fixed. Gray dots mark the original voice levels, and dashed arrows indicate which parameters each loss updates.}
    \label{fig:encoder}
\end{figure*}

\paragraph{Corrections inside the synthesizer.}
As in differentiable digital signal processing~\citep{engel2020ddsp}, the CNN predicts synthesis parameters.
At each time and frequency, the CNN replaces $1-q$ with a learned aperiodic fraction $\rho$.
It also predicts log-amplitude corrections $\delta_v$ for voice and $\delta_n$ for the sources in $P_{\rm af}$, a phase offset $\delta_\phi$, and a noise floor $P_{\rm floor}$.
With $a_v^+=\max(a_v,10^{-7})$, the corrected amplitudes, phase offsets, and noise power gain are
\begin{equation}
  \begin{aligned}
    \widetilde A_k &= a_v^+|C_k|\,t_{N,k}
        e^{\delta_{v,k}}\sqrt{1-\rho_k},\\
    \widetilde\theta_k &= \arg C_k+\delta_{\phi,k},\\
    \widetilde P &= e^{2\delta_n}P_{\rm af}
        +\rho\,e^{2\delta_v}P_v+P_{\rm floor}.
  \end{aligned}
  \label{ss:correct}
\end{equation}
The correction $\delta_v$ applies to both periodic and aperiodic voice components.

\paragraph{Waveform.}
Substituting $\widetilde A_k$ and $\widetilde\theta_k$ into \cref{ss:osc} gives the harmonic signal $\widetilde v$, which we convolve with a learned filter $h$ shared across utterances.
We use the fundamental phase $\phi$ to modulate white noise once per pitch cycle, yielding $w'$.
The CNN predicts a time-varying log gain $g$ for the noise path.
Combining the two signals gives the waveform in \cref{ss:execute},
\begin{equation}
  \widetilde x[n]=(h*\widetilde v)[n]
                +e^{g[n]}\mathcal N(\widetilde P,w')[n].
  \label{ss:synth}
\end{equation}
Appendix~\ref{app:neural} details the network and noise modulation.

\subsection{Extracting Training Programs from Recordings}
\label{sec:encoder}

Each transcript in the training corpus comes with a recording $y$.
To infer a target program $p^\star$ for the language model, we backpropagate reconstruction losses through the renderer (\cref{fig:encoder}).

\paragraph{Dense fitting.}
We align the transcript to $y$ and estimate the pitch contour.
With phone timing and pitch fixed, we optimize the remaining controls on a dense 5\,ms grid so that the formula synthesizer $\mathcal R_0$ matches the spectrum, energy, and harmonic envelope of $y$.
We constrain the controls to their allowed ranges and gradually relax the phone-specific priors on formant frequencies.

\paragraph{Renderer training.}
We resample each fitted track on its coarser program grid and omit samples that do not affect any active source.
We then use $E$ to expand the resulting sparse tracks back to 5\,ms frames.
Holding these frame-level controls fixed, we learn the renderer parameters $\eta$ jointly across recordings.
We first minimize a spectral reconstruction loss, then add adversarial and feature matching losses.
We denote the trained parameters by $\hat\eta$.

\paragraph{Level refitting.}
Resampling and neural corrections can both change the reconstructed spectrum.
We therefore freeze the trained renderer $\mathcal R_{\hat\eta}$ and refit each recording's source levels, breathiness, and spectral gains while holding timing, pitch, and resonances fixed.
We round the refitted levels and gains to the nearest decibel and serialize the controls as $p^\star$.
Appendix~\ref{app:fitting} gives the three objectives.

\subsection{Generating Programs with a Text LLM}
\label{sec:program-generation}

We pair each fitted program $p^\star$ with a prompt $\xi$ containing the transcript and formatting instructions.
During supervised fine-tuning (SFT), $\pi_\theta$ learns to predict each program token given the prompt and preceding tokens.
We train only low-rank adapters (LoRA; \citealp{hu2022lora}) on Qwen3.5-0.8B-Base~\citep{qwen2026qwen35}, keeping the pretrained weights and vocabulary fixed.\footnote{We use only the language backbone of Qwen3.5-0.8B-Base, excluding its native vision encoder and multimodal projector during both training and inference.}

\paragraph{Plan-first generation.}
\label{sec:structured-generation}
At inference, the model fills \texttt{phones} by selecting pronunciations from a lexicon and inserting pauses.
After \texttt{constants}, it writes \texttt{plan} for the full sentence.
This lets the model condition each phone's source levels and resonances on the planned timing and pitch of later phones.

\paragraph{Constrained decoding.}
\label{sec:constrained-decoding}
The decoder copies words and punctuation from the prompt.
For other fields, $\mathcal G$ masks tokens inconsistent with the phone sequence, sampling positions, or source activity established so far (Appendix~\ref{app:decoding}).

\begin{samepage}
For continuous controls such as pitch, greedy decoding ignores
the numerical distance between candidate values, while sampling
can introduce jitter into the control trajectories.
We therefore approximate the median of the predicted distribution
one digit at a time, since the median minimizes expected absolute
error.

For binary decisions such as voicing, a transition may be likely
over several steps even if staying in the current state is more
likely at each step.
To account for this uncertainty in transition timing, we use
\emph{cumulative switching}.
The decoder maintains a running product of the probabilities of
staying in the current state, carrying it across phone boundaries.
When the product falls below one half, the decoder switches
states and resets the product to one.
We convert the completed program $\widehat p$ into frame-level controls with $E$ and synthesize speech with the frozen renderer $\mathcal R_{\hat\eta}$.\par
\end{samepage}

%% file: sections/experiment.tex
\section{Experiments}
\label{sec:experiments}

\begin{table*}[!t]
\centering
\caption{\textbf{Text-to-speech synthesis on LJSpeech test sentences.} SpeechScript generates programs from text for synthesis and fits them to recordings for reconstruction. AR and NAR denote autoregressive and non-autoregressive generation.}
\label{tab:tts_main}
\small
\renewcommand{\arraystretch}{1.09}
\setlength{\tabcolsep}{4pt}
\begin{minipage}{0.96\textwidth}
\begin{tabular*}{\linewidth}{@{\extracolsep{\fill}}lclrrr@{}}
\toprule
System & Generation & Representation & WER (\%) $\downarrow$ & SIM-o $\uparrow$ & UTMOS $\uparrow$ \\
\midrule
\multicolumn{6}{@{}l}{\textit{References}} \\
Recorded speech & -- & -- & 1.59 & -- & 4.37 \\
SpeechScript reconstruction & -- & Fitted acoustic program & 1.65 & 0.907 & 4.15 \\
\midrule
\multicolumn{6}{@{}l}{\textit{Text-to-speech synthesis}} \\
VoiceCraft~\citep{peng2024voicecraft} & AR & Codec tokens & 5.22 & 0.584 & 3.08 \\
F5-TTS~\citep{chen2025f5} & NAR & Mel spectrogram & 2.47 & 0.804 & 4.16 \\
\rlap{\color[HTML]{E3EFFB}\vrule width\linewidth
  height\arraystretch\ht\strutbox depth\arraystretch\dp\strutbox}%
\textbf{SpeechScript} & AR & Acoustic program & \textbf{1.34} & \textbf{0.810} & \textbf{4.47} \\
\bottomrule
\end{tabular*}
\end{minipage}
\end{table*}

\subsection{Experimental Setup}
\label{sec:exp_setup}

\paragraph{Data and training.}
We evaluate single-speaker English synthesis on LJSpeech~\citep{ito2017ljspeech}, with 11,357 utterances for training and 200 each for validation and testing.
We train the SpeechScript renderer on 1,200 randomly selected training recordings and fine-tune the LLM on transcripts paired with fitted programs (Appendix~\ref{sec:implementation}).

\paragraph{Baselines.}
VoiceCraft~\citep{peng2024voicecraft} predicts discrete codec tokens autoregressively, while F5-TTS~\citep{chen2025f5} generates mel spectrograms via flow matching.
We train both baselines on the same training split as SpeechScript, while retaining pretrained EnCodec~\citep{defossez2023encodec} for VoiceCraft and pretrained Vocos~\citep{siuzdak2024vocos} for F5-TTS.
Specifically, we train F5-TTS from scratch, whereas for a fair comparison, we initialize VoiceCraft from the same pretrained Qwen3.5-0.8B-Base backbone as SpeechScript.

\paragraph{Metrics.}
To measure intelligibility, we compute word error rate (WER) by transcribing the synthesized speech with \href{https://huggingface.co/Qwen/Qwen3-ASR-1.7B}{\textcolor{black}{Qwen3-ASR-1.7B}}~\citep{shi2026qwen3asr}.
% Before scoring, we apply Whisper's English normalizer~\citep{radford2023whisper} to both reference and predicted transcripts.
Speaker similarity (SIM-o) is the mean cosine similarity between speaker embeddings of synthesized and recorded versions of the same sentence.
We extract these embeddings with \mbox{WavLM Large}~\citep{chen2022wavlm} and an \mbox{ECAPA-TDNN} head~\citep{desplanques2020ecapa}.
We use \mbox{UTMOS}~\citep{saeki2022utmos} to estimate naturalness.

\subsection{Text-to-Speech Synthesis}
\label{sec:tts-results}

As \cref{tab:tts_main} shows, SpeechScript achieves a WER of \textbf{1.34\%} on LJSpeech, roughly half that of F5-TTS and a quarter that of VoiceCraft.
With a \mbox{UTMOS} score of 4.47, SpeechScript also ranks highest in predicted naturalness, while its speaker similarity is comparable to that of F5-TTS. These results show that SpeechScript, despite operating purely through plain-text acoustic programs, can match or surpass continuous spectrogram and discrete codec baselines.

\begin{figure*}[t]
    \centering
    \includegraphics[width=0.85\linewidth]{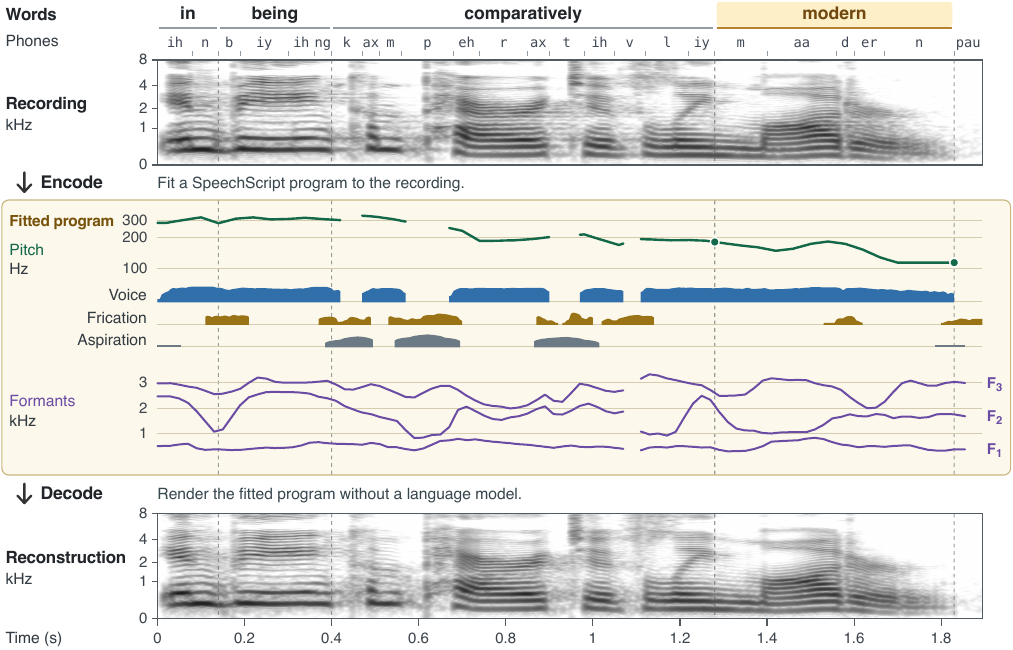}
    \caption{Reconstruction of the phrase ``in being comparatively modern.'' The top and bottom spectrograms show the recording and its reconstruction. The middle panel shows the fitted pitch contour, source levels, and first three formant frequencies. The green dots mark the beginning and end of \emph{modern}.}
    \label{fig:roundtrip}
\end{figure*}

\subsection{Reconstruction and Renderer Ablations}
\label{sec:reconstruction}

We fit programs to the test recordings to evaluate reconstruction independently of the LLM.
With the same renderer, \mbox{SIM-o} rises from 0.810 for generated programs to 0.907 for fitted programs (\cref{tab:tts_main}).
Relative to the recordings, reconstruction raises WER from 1.59\% to 1.65\% and lowers \mbox{UTMOS} from 4.37 to 4.15.
In \cref{fig:roundtrip}, both spectrograms show closer harmonic spacing as pitch falls near the end of \emph{modern}.
Interestingly, speech generated from text achieves a lower WER and a higher UTMOS score than both the original recordings and their reconstructions.
One possible explanation is that the LLM favors more typical pronunciations that score well on both metrics, whereas fitted programs preserve more of the acoustic variation specific to each recording.

\paragraph{Program extraction.}
The formula synthesizer $\mathcal R_0$ reconstructs speech with a WER of 1.37\% from dense controls and 2.04\% from sparse controls (\cref{tab:extraction-ablation}).
Even without neural corrections, the sparse controls thus preserve much of the information needed for word recognition.

\begin{table}[!htb]
\centering\small
% \captionsetup{justification=raggedright}
\caption{\textbf{Reconstruction quality at successive stages of program extraction.} The two sparse rows use identical controls. \emph{Full} adds neural corrections to \emph{Formula}. We freeze \emph{Full} for level refitting.}
\label{tab:extraction-ablation}\label{tab:renderer-comparison}
\setlength{\tabcolsep}{2pt}
\renewcommand{\arraystretch}{1.12}
\begin{tabular*}{\linewidth}{@{\extracolsep{\fill}}llrrr@{}}
\toprule
Controls & Renderer & WER (\%) $\downarrow$ & SIM-o $\uparrow$ & UTMOS $\uparrow$ \\
\midrule
Dense (5\,ms) & Formula $\mathcal R_0$ & 1.37 & 0.697 & 3.54 \\
\addlinespace[3pt]
Sparse & Formula $\mathcal R_0$ & 2.04 & 0.501 & 3.29 \\
Sparse & Full $\mathcal R_{\hat\eta}$ & 1.56 & 0.874 & 4.06 \\
\addlinespace[3pt]
Levels refitted & Full $\mathcal R_{\hat\eta}$ & 1.59 & 0.912 & 4.13 \\
Quantized & Full $\mathcal R_{\hat\eta}$ & 1.65 & 0.907 & 4.15 \\
\bottomrule
\end{tabular*}
\end{table}

With the same sparse controls, neural corrections raise \mbox{SIM-o} from 0.501 to 0.874 and \mbox{UTMOS} from 3.29 to 4.06, while reducing WER to 1.56\%.
Refitting levels and gains improves speaker similarity further while keeping timing, pitch, and resonances fixed.
Quantizing the refitted controls to program precision changes these metrics only slightly, yielding the reconstruction scores in \cref{tab:tts_main}.

\paragraph{Sampling intervals.}
We sample rapidly varying frication levels every 10\,ms and the more stable upper formants every 80\,ms.
For each schedule in \cref{tab:rate-distortion}, we resample the same dense fits and refit levels and gains with the default renderer $\mathcal R_{\hat\eta}$ frozen.

\begin{table}[!htb]
\centering\small
\caption{\textbf{Program size and reconstruction quality.} We count numeric values per phone, including pauses. The highlighted row corresponds to the quantized programs in \cref{tab:extraction-ablation}.}
\label{tab:rate-distortion}
\setlength{\tabcolsep}{2pt}
\renewcommand{\arraystretch}{1.12}
\begin{tabular*}{\linewidth}{@{\extracolsep{\fill}}lrrr@{}}
\toprule
Intervals (ms) & Values/phone $\downarrow$ & WER (\%) $\downarrow$ & UTMOS $\uparrow$ \\
\midrule
10 & 194 & 1.71 & 4.11 \\
20 & 101 & 1.56 & 4.14 \\
40 & 54 & 1.65 & 3.82 \\
\addlinespace[3pt]
5 / 10 / 20 / 40 & 120 & 1.68 & 4.07 \\
\rlap{\color[HTML]{E3EFFB}\vrule width\linewidth
  height\arraystretch\ht\strutbox depth\arraystretch\dp\strutbox}%
\textbf{10 / 20 / 40 / 80} & \textbf{64} & \textbf{1.65} & \textbf{4.15} \\
20 / 40 / 80 / 160 & 35 & 1.77 & 3.54 \\
\bottomrule
\end{tabular*}
\end{table}

Our default 10/20/40/80\,ms schedule uses 64 values per phone, down from 101 at a uniform 20\,ms interval, with similar \mbox{UTMOS} and slightly higher WER.
A uniform 40\,ms interval matches the default schedule's WER but lowers \mbox{UTMOS} from 4.15 to 3.82.

\subsection{Program Generation}
\label{sec:executability}

\paragraph{Generation order.}
We compare the plan-first model with a variant trained to generate one phone at a time (\cref{tab:program-ablations} in Appendix~\ref{app:ablations}).
WER is 1.34\% for the plan-first model and 1.38\% for the phone-wise variant. Both score 4.47 on \mbox{UTMOS}.
The median pitch span (10th--90th percentile range of voiced $f_0$) is wider with plan-first generation at 9.42 semitones, compared with 9.00 for phone-wise generation and 10.73 for the recordings.

\paragraph{Decoding strategies.}
We decode the same plan-first SFT checkpoint in five ways (\cref{tab:decoding-ablation}).
With unconstrained greedy decoding, \textbf{16\%} of programs run on the first attempt. All four grammar-constrained strategies reach \textbf{100\%}.
Among these four, \mbox{UTMOS} varies little and combining the digitwise median with cumulative switching gives the lowest WER.

\begin{table}[!htb]
\centering\small
\caption{Execution rate and speech quality by decoding strategy. \emph{Executable} is the percentage of programs that parse without warnings and render on the first attempt.}
\label{tab:decoding-ablation}\label{tab:execution}
\setlength{\tabcolsep}{2pt}
\renewcommand{\arraystretch}{1.12}
\begin{tabular*}{\linewidth}{@{\extracolsep{\fill}}lccc@{}}
\toprule
Decoding strategy & Executable & WER (\%) $\downarrow$ & UTMOS $\uparrow$ \\
\midrule
Unconstrained greedy{\normalsize$^{\ast}$} & 16\% & 1.13 & 4.44 \\
\midrule
Constrained greedy & 100\% & 1.43 & 4.45 \\
\quad $+$ Digitwise median & 100\% & 1.40 & \textbf{4.48} \\
\quad $+$ Cumulative switching & 100\% & 1.49 & 4.46 \\
\quad $+$ Both & 100\% & \textbf{1.34} & 4.47 \\
\bottomrule
\end{tabular*}
\par\smallskip
\begin{minipage}{\linewidth}
\footnotesize
{\normalsize$^{\ast}$}\,\textit{WER and UTMOS are computed on the 32 executable programs only and are not directly comparable with the other rows.}
\end{minipage}
\end{table}

\subsection{Editing Generated Speech}
\label{sec:editing}

We test how closely the rendered speech follows pitch and timing edits to each generated test program without rerunning the LLM.
To shift pitch by $s$ semitones (st), we multiply the selected samples by $2^{s/12}$ and round to the nearest Hz.
We measure the pitch change $\Delta h$ with Praat~\citep{boersma2021praat} on frames voiced before and after editing (Appendix~\ref{app:editing}).

\begin{samepage}
\paragraph{Global pitch shifts.}
For shifts of $\pm3$ and $\pm6$ semitones, the mean measured shift is within 0.01 semitones of each target (\cref{tab:global-control} in Appendix~\ref{app:editing}).
WER changes little, while larger shifts in either direction reduce speaker similarity.\par
\end{samepage}

\begin{figure}[!htb]
  \centering
  \includegraphics[width=\linewidth]{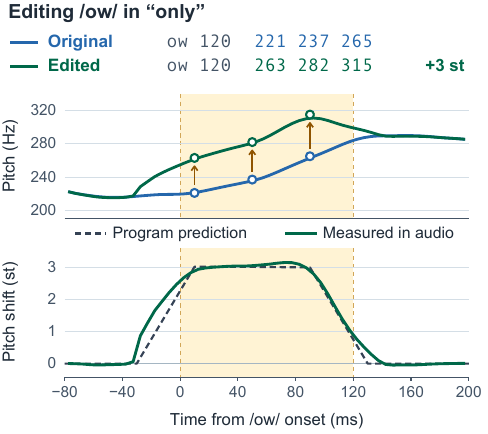}
  \caption{Raising the pitch of /ow/ in \emph{only} by three semitones. Shading marks the 120\,ms vowel. In the top panel, circles show the program values and lines trace pitch in the audio. In the bottom panel, the dashed line shows the shift predicted by log-pitch interpolation and the solid line shows the measured shift.}
  \label{fig:edit-response}
\end{figure}

\paragraph{Local pitch shifts.}
We raise the three pitch samples of /ow/ in \emph{only} by three semitones (\cref{fig:edit-response}).
Log-pitch interpolation predicts a constant shift between the first and last edited samples and a linear taper on either side (\mbox{\cref{ss:edit-response}} in Appendix~\ref{app:editing}).
The measured pitch shift closely follows this contour.

\paragraph{Combining edits.}
In each sentence, we choose an interior word with one primary stress.
We raise the pitch of the stressed syllable by three semitones, insert 200\,ms of silence before the word, or do both.
To compare each edit with the original, we align corresponding phones and exclude the added silence.

\begin{table}[!htb]
\centering\small
\caption{Local and composed edits on the test set. The accent edit raises pitch by three semitones on the stressed syllable alone. We average the absolute pitch change $|\Delta h|$ over jointly voiced frames in the entire target word and, separately, over those more than 200\,ms from it. $\Delta T$ is the mean change in utterance duration.}
\label{tab:local-edits}
\setlength{\tabcolsep}{2pt}
\renewcommand{\arraystretch}{1.12}
\begin{tabular*}{\linewidth}{@{\extracolsep{\fill}}lrrr@{}}
\toprule
Edit & Target word (st) & Outside (st) & $\Delta T$ (ms) \\
\midrule
Accent ($+3$\,st) & 1.585 & 0.013 & $0$ \\
Pause ($+200$\,ms) & 0.074 & 0.023 & $+200$ \\
\midrule
Accent + pause & 1.631 & 0.025 & $+200$ \\
\bottomrule
\end{tabular*}
\end{table}

The pause lengthens the rendered utterance by 200\,ms on average, with or without the accent (\cref{tab:local-edits}).
For both accent edits, the mean absolute pitch change is about 1.6 semitones across the word, including unstressed syllables.
More than 200\,ms from the word, it stays \textbf{below 0.03 semitones} for all three edits.

%% file: sections/appendix.tex
\section{SpeechScript Program Specification}
\label{app:spec}

\subsection{Reading the Program}
\label{app:fields}

A SpeechScript program specifies 32 time-varying acoustic controls and 11 utterance-level constants (\cref{tab:acoustic-controls}).
The \texttt{phones} block lists the phones and pauses, and \texttt{constants} stores the values shared across the utterance.
The rows of \texttt{plan}, \texttt{sources}, and \texttt{tract} follow the order in \texttt{phones}.
Each phone row in \texttt{plan} gives a duration followed by any pitch samples, so the field labels \texttt{D} and \texttt{P} are implicit.
The \texttt{sources} block gives the levels of voicing (\texttt{V}), aspiration (\texttt{H}), and frication (\texttt{N}).
The remaining tracks appear in \texttt{tract}, where commas separate successive samples of a field.

The plan summarizes the duration, median pitch, and 10th and 90th pitch percentiles for the utterance and for each phrase between pauses.
These summaries and the word labels guide generation. The renderer reads timing and pitch from the phone rows.

\begin{table}[!ht]
\centering
\caption{Acoustic controls in SpeechScript. Intervals describe how often each control is sampled in the program. Indices identify the components of $\mathbf c_t$ after expansion to 5\,ms frames. Duration sets the time axis and has no index.}
\label{tab:acoustic-controls}
\small
\setlength{\tabcolsep}{4.5pt}
\setlength{\aboverulesep}{2pt}
\setlength{\belowrulesep}{2pt}
\newcommand{\controlskip}{\addlinespace[2pt]}
\newcommand{\controlgroup}[1]{%
  \multicolumn{6}{@{}l}{\textcolor[HTML]{184F86}{\textit{#1}}}}
\begin{tabularx}{\linewidth}{@{}llcrr>{\raggedright\arraybackslash}X@{}}
\toprule
Symbol & Parameter & Unit & Interval & Index & Acoustic interpretation \\
\midrule
\controlgroup{Prosody} \\
\controlskip
\texttt{D} & Phone duration & ms & Per phone & -- & Length of a phone or pause, rounded to 5\,ms. \\
\controlskip
\texttt{P} & Pitch $f_0$ & Hz & 40\,ms & 0 & Sets the harmonic spacing. \\
\midrule
\controlgroup{Glottal source} \\
\controlskip
\texttt{V} & Voice level & dB & 10\,ms & 1 & Level of the periodic source. Breath noise scales with its amplitude. \\
\controlskip
\texttt{R} & Pulse shape $R_d$ & -- & 40\,ms & 5 & A smaller $R_d$ sharpens glottal closure and strengthens upper harmonics. \\
\controlskip
\texttt{breath} & Breathiness ratio & dB & Utterance & 4 & Breath noise relative to the voice. \\
\controlskip
\texttt{H} & Aspiration level & dB & 40\,ms & 2 & Glottal noise that can occur without voicing, as in /h/ and aspirated stops. \\
\midrule
\controlgroup{Frication and stop releases} \\
\controlskip
\texttt{N} & Frication level & dB & 10\,ms & 3 & Turbulent noise from an oral constriction or a stop release. \\
\controlskip
\texttt{S} & Frication band levels & dB & 40\,ms & 28--34 & Shape the frication spectrum, which typically peaks at a higher frequency in \emph{see} than in \emph{she}. \\
\midrule
\controlgroup{Vocal tract resonances} \\
\controlskip
\texttt{F} & First formant $F_1$ & Hz & 20\,ms & 6 & Lowering the tongue generally raises $F_1$. \\
\controlskip
\texttt{F} & Second formant $F_2$ & Hz & 20\,ms & 7 & Tongue fronting tends to raise $F_2$ and lip rounding to lower it. \\
\controlskip
\texttt{F} & Third formant $F_3$ & Hz & 20\,ms & 8 & A low $F_3$ is a cue to English /r/. \\
\controlskip
\texttt{X} & Upper formants $F_4,F_5$ & Hz & 80\,ms & 9--10 & Depend on vocal tract length and shape, contributing to timbre. \\
\controlskip
\texttt{B} & Bandwidths $B_1$--$B_3$ & Hz & 40\,ms & 11--13 & Larger values speed decay and broaden the peaks at $F_1$--$F_3$. \\
\controlskip
\texttt{B4}, \texttt{B5} & Bandwidths $B_4,B_5$ & Hz & Utterance & 14--15 & Larger values broaden and weaken the peaks at $F_4$ and $F_5$. \\
\controlskip
\texttt{Fh} & Four higher resonances & Hz & Utterance & 35--38 & Set which frequencies above $F_5$ the vocal tract emphasizes. \\
\controlskip
\texttt{Bh} & Bandwidths above $F_5$ & Hz & Utterance & 39--42 & Larger bandwidths flatten the peaks at \texttt{Fh}. \\
\midrule
\controlgroup{Nasal coupling} \\
\controlskip
\texttt{+} & Nasal pole $F_{\rm np},B_{\rm np}$ & Hz & 20\,ms & 24--25 & A low resonance due to nasal coupling. Increasing $B_{\rm np}$ broadens and weakens the peak. \\
\controlskip
\texttt{+} & Nasal zero $F_{\rm nz},B_{\rm nz}$ & Hz & 20\,ms & 26--27 & A spectral dip whose frequency typically rises from /m/ to /n/ to /ng/. Increasing $B_{\rm nz}$ broadens the dip and reduces its depth. \\
\midrule
\controlgroup{Equalization} \\
\controlskip
\texttt{A} & Formant gains & dB & 40\,ms & 16--19 & Adjust the energy around $F_1$--$F_4$ as the formants move. \\
\controlskip
\texttt{G} & High-band gains & dB & 80\,ms & 20--23 & Adjust voice and aspiration at 5.6, 7.0, 8.6, and 10.2\,kHz. \\
\bottomrule
\end{tabularx}
\par\vspace{4pt}
\begin{minipage}{\linewidth}
\footnotesize
\textit{Note.} The vocal tract filters voice and glottal noise, while frication bypasses it. Fitted values of $R_d$ and the bandwidths only approximate the underlying physiology. Equalizer gains have no direct physiological interpretation.
\end{minipage}
\end{table}

\noindent\begin{minipage}{\linewidth}
\textbf{Example.}
For \emph{There}, the first word of LJSpeech utterance LJ006-0046, we retain the fitted controls and recompute both summaries for the word in isolation.
\par\smallskip
\hrule
\begingroup
\small
\begin{verbatim}
phones:
> There dh eh r
constants: B4 240 B5 290 breath -44 Fh 7320 8070 8840 9950 Bh 530 500 990 380
plan: 100 ms, pitch 255 (250-260)
phrase: 100 ms, pitch 255 (250-260)
> There
dh 30 249
eh 30
r 40 261
sources:
dh V - -29 -22 N -47 -60 -49
eh V -20 -18 -16 N -56 -66 -
r V -14 -18 -17 -15
tract:
dh R 1.35 F 480 2140 3120 B 50 70 150 A -2 4 -4 3 S 6 -1 9 -2 -10 -17 -3
eh F 520 2190 2930,520 2110 2620 X 3880 4600 G 13 -9 7 18
r R 1.00 F 480 1610 2480,450 1100 2430 B 80 60 160 A 1 1 -3 6 S -8 7 -8 1 0 -32 9
\end{verbatim}
\endgroup
\hrule
\par\smallskip
The three \texttt{V} levels indicate that /eh/ is voiced even though \texttt{eh 30} has no pitch sample.
Interpolation between /dh/ and /r/ gives a pitch of about 255\,Hz at 40\,ms.
The \texttt{S} values in /r/ likewise shape the frication in the preceding vowel, even though frication is off in /r/ itself.
\end{minipage}

\subsection{Expansion to Frame Controls}
\label{app:expansion}

We round durations to 5\,ms, pitch to 1\,Hz, other frequencies and bandwidths to 10\,Hz, and levels to 1\,dB.
The program encodes $R_d$ from 0.5 to 2.7 in steps of 0.05.

\paragraph{Sampling grid.}
Each track has its own sampling grid, which runs continuously across phone boundaries.
Let $d_i$ be the duration of phone $i$ in 5\,ms frames and $T_i=\sum_{\ell=1}^i d_\ell$ its end time, with $T_0=0$.
On track $j$ with stride $s_j\in\{2,4,8,16\}$ frames, samples fall at $t_{j,m}=s_j(m+\tfrac12)$ for $m=0,1,\ldots$.
The number of sample positions in $[T_{i-1},T_i)$ is
\begin{equation}
  N_{ij} =
  \left\lceil\frac{T_i}{s_j}-\frac12\right\rceil -
  \left\lceil\frac{T_{i-1}}{s_j}-\frac12\right\rceil .
  \label{ss:grid}
\end{equation}

\paragraph{Missing samples.}
In \texttt{sources}, a level of $L$\,dB corresponds to an amplitude of $10^{L/20}$.
A dash sets one amplitude sample to zero. Omitting a source sets all its samples in that phone to zero.
In \texttt{plan}, a dash marks a missing pitch sample. We omit the pitch field if the phone has no pitch samples.

We fill gaps in pitch and tract controls with the nearest sample on the same track, choosing the earlier sample in a tie.
For a missing nasal field (\texttt{+}), we copy the nearest pole and match the zero to its frequency and bandwidth so that the two cancel.

For tracks missing throughout the utterance, the defaults are 200\,Hz for pitch, $R_d=1$ for pulse shape, $(500,1500,2500,3800,4900)$\,Hz for $F_1$--$F_5$, and $(100,120,180)$\,Hz for $B_1$--$B_3$.
The nasal pole and zero both default to 300\,Hz with a bandwidth of 100\,Hz.
The default levels are 0\,dB for \texttt{A} and \texttt{G} and $-20$\,dB for \texttt{S}.

\paragraph{Interpolation.}
Let $u_{j,m}$ denote the sample at $t_{j,m}$ after filling any gaps.
For a frame $t$ between consecutive samples, we set $\alpha=(t-t_{j,m})/s_j$ and interpolate according to
\begin{equation}
  g_j(c_{j,t})=(1-\alpha)g_j(u_{j,m})
                  +\alpha g_j(u_{j,m+1}),
  \label{ss:expand}
\end{equation}
where $g_j$ is the logarithm for pitch, bandwidths, and nasal parameters, and the identity otherwise.
We interpolate source levels in linear amplitude and \texttt{A}, \texttt{G}, and \texttt{S} in dB.
Outside the grid we hold the nearest endpoint fixed.
The interpolated tracks and utterance-level constants form $\mathbf c=E(p)$.

\section{Differentiable Speech Synthesizer}
\label{app:synthesizer}

\subsection{Formula Synthesizer}
\label{app:dsp}

\paragraph{Vocal tract.}
In \cref{ss:tract}, the nasal sections $R_{\rm np}$ and $R_{\rm nz}$ have the same form as $R_j$.
The \texttt{A} equalizers track $F_1$--$F_4$ with a width of 0.7 octaves.
The \texttt{G} equalizers have fixed centers at 5.6, 7.0, 8.6, and 10.2\,kHz and a width of 0.5 octaves.

\paragraph{Glottal source and harmonics.}
The Liljencrants--Fant lookup table covers 256 harmonics and 768 values of $R_d$ from 0.3 to 2.7.
We double the positive-frequency Fourier coefficients to obtain a one-sided amplitude spectrum and interpolate log magnitudes and unwrapped phases at noninteger harmonic indices.
The renderer synthesizes up to 160 harmonics, with a linear taper from unity at $0.49f_s$ to zero at Nyquist.

\paragraph{Noise.}
In \cref{ss:power}, $a_{\rm asp}$ and $a_n$ are the linear amplitudes of \texttt{H} and \texttt{N}.
The \texttt{breath} value $b_{\rm dB}$ gives the linear ratio $b=10^{b_{\rm dB}/20}$.
We attenuate low frequencies in the glottal noise with $U(f)=f^2/(f^2+250^2)$, where $f$ is in Hz.
The seven \texttt{S} levels specify the frication spectrum at 0.7, 1.5, 2.7, 4.0, 5.5, 7.5, and 10\,kHz.
We interpolate these levels in dB over log frequency, holding the endpoints fixed.
The resulting level $L_S(f)$ gives $S(f)=10^{L_S(f)/10}$.
For aperiodic voice, $f_s/(4f_0)$ matches the noise power over one harmonic spacing to that of a unit sinusoid.

We add $10^{-20}$ to the noise power spectrum $P$ before normalization to avoid division by zero in silent frames.
With $\bar P$ denoting the mean over frequency, $\mathcal N(P,w)$ filters white noise by $\sqrt{P/\bar P}$ in the STFT domain (256-sample Hann window, 64-sample hop) and applies the gain $\sqrt{\bar P}$ at sample resolution.
The full renderer applies the same filter to $\widetilde P$ and $w'$.

\subsection{Neural Corrections}
\label{app:neural}

\paragraph{Temporal CNN.}
The CNN takes 35 controls per frame (the 32 time-varying tracks, \texttt{breath}, \texttt{B4}, and \texttt{B5}) and two 48-bin log-mel amplitude spectra, one for voice and one for aspiration and frication combined.
The four higher resonances (\texttt{Fh}, \texttt{Bh}) enter only through $H(f)$.
A width-5 convolution maps the 131 inputs to 192 channels.
Four residual blocks follow, each with two width-3 convolutions. The dilation pairs are $(1,1)$, $(3,1)$, $(1,1)$, and $(3,1)$, respectively.

\paragraph{Spectral corrections.}
Of the 141 CNN outputs per frame, $\delta_v$ and $\delta_n$ each use 48 channels, and $\delta_\phi$ and $b_{\rm floor}$ each use 16.
We constrain the log floor amplitude $b_{\rm floor}$ to $[-14,-2]$.
To bound the corrections in \cref{ss:correct}, we apply $B_r$ to the raw outputs $x$, using $r=4$ for the log-amplitude corrections and $r=2\pi$ for phase.
\begin{equation}
  B_r(x)=r\tanh(x/r),\qquad a_v^+=\max(a_v,10^{-7}),\qquad
  P_{\rm floor}=e^{2b_{\rm floor}}U+10^{-14}.
  \label{ss:bounded}
\end{equation}

\paragraph{Noise modulation.}
The remaining outputs specify the aperiodic fraction $\rho$ in eight channels, the modulation depth $d$, and four log gains $g$ per frame.
Sigmoids constrain $\rho$ and $d$ to $[0,1]$.
We modulate the white noise once per glottal cycle according to
\begin{equation}
  w'[n]=w[n]\,\frac{1+d[n]\cos(\phi[n]-\psi)}{\sqrt{1+d[n]^2/2}}.
  \label{ss:mod}
\end{equation}
For fixed $d$, the modulation factor has unit mean square over a cycle.
We interpolate the log gains, bounded between $-3$ and $3$, to audio sample times.
The modulation phase $\psi$ and the 129-tap filter $h$ are shared across utterances.

\section{Program Extraction}
\label{app:fitting}

\paragraph{Spectral losses.}
The STFT loss sums the mean absolute errors in log magnitude and linear magnitude, with the latter normalized by the mean target magnitude.
The mel loss measures mean absolute error in log mel power.
Superscripts denote the number of resolutions averaged in each term.
Renderer training and level refitting share the reconstruction loss
\begin{equation}
  \mathcal D_{\rm rec}=10\mathcal L_{\rm STFT}^{(4)}+20\mathcal L_{\rm mel}^{(4)}.
  \label{ss:reconstruction}
\end{equation}
The (Hann window, hop, mel bands) settings are $(256,64,32)$, $(512,128,64)$, $(1024,256,80)$, and $(2048,512,80)$, with window and hop lengths in samples.

\subsection{Dense Fitting}
\label{app:dense}\label{sec:dense-fitting}

\paragraph{Pitch and source activity.}
We align each transcript with the Montreal Forced Aligner~\citep{mcauliffe2017mfa}.
A frame is a voicing candidate if SwiftF0~\citep{nieradzik2025swiftf0} reports a confidence of at least 0.5 or REAPER~\citep{talkin2015reaper} detects voicing.
In voiceless consonants and pauses, we keep only candidates within 10\,ms of a boundary.
% After discarding voiced runs shorter than 15\,ms, we interpolate confident SwiftF0 estimates in log frequency within each run.
% REAPER supplies pitch for runs without a confident estimate.

We allow voicing in sonorants and within 10\,ms of voiced frames, frication within 25\,ms of obstruents or pauses, and nasal coupling within 20\,ms of nasal phones.
Outside the nasal regions, the pole and zero cancel.

\paragraph{Fitting objective.}
We initialize formants from phone-specific priors and source gains from the local RMS level.
For recording $y$, the feasible set $\mathcal C_y$ fixes pitch and timing, bounds the remaining controls, and enforces the activity masks.
With the formula synthesizer $\mathcal R_0$ fixed, we optimize $\mathbf c\in\mathcal C_y$ for $N$ steps.
At step $i=0,\ldots,N-1$, we set $\tau=i/(N-1)$ and minimize
\begin{equation}
  \mathcal J_{\rm dense}(\mathbf c,\tau)
  =\mathbb E_w[\mathcal D_\tau(\mathcal R_0(\mathbf c,w),y)]
  +3\mathcal L_{\rm env}(\mathbf c,y)+\Omega_\tau(\mathbf c).
  \label{ss:dense}
\end{equation}
In the waveform distance $\mathcal D_\tau$, the mel weight increases linearly from 2 to 6,
\begin{equation}
  \mathcal D_\tau =
     \mathcal L_{\rm STFT}^{(6)}
     +(2+4\tau)\mathcal L_{\rm mel}^{(1)}
     +2\mathcal L_{\rm comb}+4\mathcal L_{\rm RMS}.
  \label{ss:distance}
\end{equation}
The six STFT resolutions include the four in \cref{ss:reconstruction} plus 64- and 128-sample windows.
Windows of at most 256 samples resolve individual glottal pulses, whose timing we do not fit.
At these resolutions we exclude voiced regions and a 10\,ms margin on either side.
The mel loss uses 64 bands and a 1024-sample window, and the RMS loss compares log levels over 20\,ms.

On voiced frames, $\mathcal L_{\rm comb}$ measures errors in the level between harmonics and its contrast with the harmonic peaks.
The envelope loss $\mathcal L_{\rm env}$ compares log harmonic amplitudes with $\tfrac12\log(4f_0 P_{\rm env}/f_s)$, where $P_{\rm env}$ is the CheapTrick power envelope~\citep{morise2015cheaptrick}.
We weight the bands 0--1, 1--3, and 3--5\,kHz by $1$, $0.5$, and $0.2$, respectively.

\paragraph{Regularization.}
We penalize the mean squared second difference $J(\mathbf X)$ of each track $\mathbf X$ with weight $\lambda_{\mathbf X}$ (\cref{tab:smoothness}).
We also penalize separations below 250\,Hz between adjacent formants and gradually relax the penalty on deviations from the initial frequencies $F_j^{\rm init}$.
Writing $[x]_+=\max(x,0)$, we obtain
\begin{equation}
  \begin{aligned}
    J(\mathbf X)&=\left\langle(X_{t+1,k}-2X_{t,k}+X_{t-1,k})^2\right\rangle_{t,k},\\
    \Omega_\tau&=\sum_{\mathbf X}\lambda_{\mathbf X}J(\mathbf X)
    +10\left\langle\frac{[250+F_j-F_{j+1}]_+}{1000}\right\rangle
    +(0.55-0.5\tau)
       \left\langle\left(\frac{F_j-F_j^{\rm init}}{400}\right)^2
       \right\rangle\\
    &\quad+0.02\langle|\mathbf A|\rangle+0.005\langle|\mathbf G|\rangle.
  \end{aligned}
  \label{ss:smooth}
\end{equation}
Angle brackets denote averages over valid frames $t$ and channels $k$.
The two formant penalties average over time and $j=1,\ldots,4$, with frequencies in Hz.

\begin{table}[ht]
\centering
\begin{minipage}{.78\linewidth}
\centering\small
\caption{Smoothness weights $\lambda_{\mathbf X}$ for dense fitting. Each track in a group receives the same weight. We measure source amplitudes before masking.}
\label{tab:smoothness}
\renewcommand{\arraystretch}{1.12}
\setlength{\tabcolsep}{4pt}
\begin{tabular*}{\linewidth}{@{\extracolsep{\fill}}llr@{\hspace{2.5em}}llr@{}}
\toprule
Vocal tract & Track $\mathbf X$ & Weight & Source & Track $\mathbf X$ & Weight \\
\cmidrule(r{2.5em}){1-3}\cmidrule{4-6}
Formant frequencies & $\mathbf F/1000$ & 600.0 & Pulse shape & $R_d$ & 150.0 \\
Formant bandwidths & $\log\mathbf B$ & 30.0 & Breathiness ratio & $\log b$ & 10.0 \\
Nasal frequencies & $\log F_{\rm np},\ \log F_{\rm nz}$ & 60.0 & Voice amplitude & $\log a_v$ & 0.5 \\
Nasal bandwidths & $\log B_{\rm np},\ \log B_{\rm nz}$ & 30.0 & Aspiration amplitude & $\log a_{\rm asp}$ & 0.5 \\
Equalizer centers & $\log(F_1,\ldots,F_4)$ & 150.0 & Frication amplitude & $\log a_n$ & 0.2 \\
Equalizer gains (dB) & $\mathbf A,\ \mathbf G$ & 1.5 & Frication levels (dB) & $\mathbf S$ & 0.6 \\
\bottomrule
\end{tabular*}
\end{minipage}
\end{table}

\subsection{Sparsification and Shared Renderer Training}
\label{sec:sparsification}\label{sec:renderer-training}

\paragraph{Sample retention.}
Let $\mathbf c^\star$ denote the dense fit for recording $y$.
We sample each time-varying track on its program grid, $u^0_{j,m}=c^\star_{j,t_{j,m}}$, and take the utterance medians of $B_4$, $B_5$, and $b$.
We mark a source active when its amplitude exceeds $3\times10^{-4}$ of its peak.

We retain pitch and tract samples that influence an active source, even across a phone boundary.
Pitch and pulse shape affect voice, the vocal tract shapes voice and aspiration, and the seven \texttt{S} bands shape frication.
Let $M_j(t)$ indicate whether any source shaped by track $j$ is active at frame $t$.
Between the first and last samples on the regular grid, the interpolation weight is $W_{jtm}=\max(0,1-|t-t_{j,m}|/s_j)$.
Outside this interval, the nearest endpoint has unit weight.
The retention indicator for sample $m$ is
\begin{equation}
  I_{j,m}=\mathbf 1\{\exists\,t:\ W_{jtm}>0\ \text{and}\ M_j(t)=1\}.
  \label{ss:support}
\end{equation}
For nasal samples, we also require the rounded pole and zero frequencies to differ.
We round each retained value to the precision of its field.

\paragraph{Shared renderer training.}
For renderer training only, we add the first and last frames of each recording to the sampling grid.
We expand the sparse samples to frame controls $\mathbf c_y^0$ and hold them fixed while training the CNN, filter $h$, and modulation phase $\psi$.
Given a recorded segment and its reconstruction $\mathcal R_\eta(\mathbf c_y^0,w)$, we minimize
\begin{equation}
  \mathcal L_{\rm G}(\eta)=\mathbb E\!\left[
    \mathcal D_{\rm rec}
    +\lambda_s(\mathcal L_{\rm adv}+2\mathcal L_{\rm FM})\right].
  \label{ss:generator}
\end{equation}
The expectation is over paired segments and noise draws.
We set $\lambda_s=0$ for the first 1,000 updates and $\lambda_s=1$ thereafter.
We use a least-squares adversarial loss $\mathcal L_{\rm adv}$ and a feature matching loss $\mathcal L_{\rm FM}$ that measures the $L_1$ distance between discriminator activations for real and synthesized segments.
We update the discriminators separately.

\subsection{Level Refitting}
\label{app:refitting}\label{sec:refit}

With the trained renderer $\mathcal R_{\hat\eta}$ frozen, we refit the source levels, breathiness, equalizer gains, and frication band levels $\mathbf a=(V,H,N,b,\mathbf A,\mathbf G,\mathbf S)$.
We initialize $\mathbf a$ at the sparse values $\mathbf a^0$ and keep all other fields $\mathbf r^0$ fixed, including the source activity states.
Writing $\mathbf c(\mathbf a)=E(\mathbf a,\mathbf r^0)$, we solve
\begin{equation}
  \min_{\mathbf a}\quad
  \mathbb E_w\!\left[\mathcal D_{\rm rec}
    \bigl(\mathcal R_{\hat\eta}(\mathbf c(\mathbf a),w),y\bigr)\right]
  +\Omega_{\rm refit}\bigl(\mathbf c(\mathbf a)\bigr).
  \label{ss:refit}
\end{equation}

We omit the discriminator and reuse the smoothness weights for the expanded gains and frication band levels, measured in dB on the 5\,ms grid.
The penalty is
\begin{equation}
  \Omega_{\rm refit}=1.5J(\mathbf A)+1.5J(\mathbf G)+0.6J(\mathbf S).
  \label{ss:refitreg}
\end{equation}
We round the refitted levels and gains to the nearest decibel and serialize the controls as the target program $p^\star$.

\section{Language Model Training and Decoding}
\label{app:decoding}

The prompt $\xi$ contains formatting instructions and the input sentence with its original capitalization and punctuation.
We fine-tune $\pi_\theta$ to predict the tokens of $p^\star$ in sequence, excluding the prompt and padding from the cross-entropy loss.

\paragraph{Program grammar.}
The decoder copies words and punctuation from the prompt, retaining word labels in \texttt{phones} and \texttt{plan}.
It selects pronunciations from a lexicon, inserts pauses, and generates \texttt{constants} followed by \texttt{plan}.
Each phone's start time and duration determine the number of sample positions on each track (\cref{ss:grid}).
The activity states in \texttt{sources} determine which samples appear in \texttt{tract} (\cref{ss:support}).
The nasal field \texttt{+} is optional when the pole and zero cancel.
An end marker follows \texttt{tract}.

\paragraph{Token probabilities.}
For fields generated by the model, we restrict the vocabulary to tokens observed in the first 400 training programs after removing word labels.
At step $m$, let $\widehat z_{<m}$ be the program prefix and $\mathcal A_m$ the subset of this vocabulary that can legally extend it.
The constrained next-token distribution is
\begin{equation}
  q_m(a)=\frac{\mathbf 1\{a\in\mathcal A_m\}
    \pi_\theta(a\mid\xi,\widehat z_{<m})}
    {\sum_{b\in\mathcal A_m}\pi_\theta(b\mid\xi,\widehat z_{<m})}.
  \label{ss:mask}
\end{equation}
We sum the probabilities of tokens that represent the same action, such as ending a number.

\paragraph{Cumulative switching.}
We track pitch presence and each source's activity separately, with $q_{\rm on}$ denoting the probability of the on state.
For source levels, a dash can mark an inactive sample or begin a negative number.
Let $a$, $b$, and $c$ be the probability masses of a nonnegative prefix, a dash with an unresolved continuation, and a dash ending the line, respectively.
If a digit follows the unresolved dash with probability $q$, then $q_{\rm on}=(a+bq)/(a+b+c)$.

Each field starts in the off state ($o=0$) with survival probability $S=1$.
At each decision, we multiply $S$ by the probability of remaining in the current state $o\in\{0,1\}$,
\begin{equation}
  S\gets S\bigl[o\,q_{\rm on}+(1-o)(1-q_{\rm on})\bigr].
  \label{ss:switch}
\end{equation}
When $S<1/2$, we switch states and reset $S$ to one.
Both $o$ and $S$ persist across phone boundaries.
Omitting a source for an entire phone counts as one off decision.

\paragraph{Digitwise median.}
For unsigned values, we start at quantile $u_m=1/2$.
For a signed source level, the probability of a negative value given activity is $p_-=bq/(a+bq)$.
If $p_->1/2$, we choose a negative sign and start the magnitude at quantile $u_m=1-1/(2p_-)$.
Otherwise, we choose a nonnegative value and start at $u_m=(1/2-p_-)/(1-p_-)$.

Let $r_m$ be the distribution over legal digits after summing token probabilities for each digit and renormalizing.
For digit order $\prec$, the mass preceding $d$ is $F_m^-(d)=\sum_{e\prec d}r_m(e)$.
We choose the digit whose interval contains $u_m$ and rescale the quantile within that interval,
\begin{equation}
  \begin{aligned}
    F_m^-(d)&\le u_m<F_m^-(d)+r_m(d),\\
    u_{\rm next}&=\frac{u_m-F_m^-(d)}{r_m(d)}.
  \end{aligned}
  \label{ss:median}
\end{equation}
We stop when ending the number is more probable than continuing it or when no digit is legal.

For fixed-length unsigned values, numerical digit order gives an exact median.
With variable lengths, \texttt{40} can be a complete value or the start of \texttt{400}.
To approximate the median, we group the training values for each field by leading digit and order the groups by the most common length of their integer part, shortest first.
We use numerical order to break ties and for all subsequent digits.

\section{Training Hyperparameters}
\label{sec:implementation}

\paragraph{Program extraction.}
For each recording, we run 1,500 steps of dense fitting at an initial learning rate of 0.03 and 300 steps of level refitting at an initial rate of 0.01.
Both stages use Adam~\citep{kingma2015adam} with cosine decay and a fresh draw of Gaussian noise at each step.

\paragraph{Renderer.}
\label{tab:renderer-training}
We draw batches of 16 random segments, each 16,384 samples long, from the 1,200 training recordings used for the renderer (\cref{sec:exp_setup}).
We run AdamW~\citep{loshchilov2019decoupled} for 60,000 steps with $\beta=(0.8,0.99)$ and learning rate $2\times10^{-4}(0.99998)^s$ at step $s$.

The period discriminators~\citep{kong2020hifigan} use periods of 2, 3, 5, 7, and 11 samples.
The spectrogram discriminators~\citep{jang2021univnet} use (FFT size, hop, window length) settings of $(1024,120,600)$, $(2048,240,1200)$, and $(512,50,240)$ samples.

\paragraph{SpeechScript language model.}
We apply rank-256 LoRA~\citep{hu2022lora} with $\alpha=512$ and dropout $0.05$ to all linear layers of the frozen Qwen3.5-0.8B-Base backbone~\citep{qwen2026qwen35}.
We train the adapters for four epochs with AdamW, increasing the learning rate linearly to $10^{-4}$ over the first 3\% of updates and then applying cosine decay.

\section{Program Generation and Prosody}
\label{app:ablations}

We compare pitch span across generation strategies (\cref{tab:program-ablations}).
For each sentence, we compute the difference in semitones between the 90th and 10th percentiles of voiced $f_0$.
We estimate $f_0$ every 10\,ms with Praat's autocorrelation method over 75--600\,Hz using Parselmouth~\citep{boersma2021praat,jadoul2018parselmouth}.

\begin{table}[!htbp]
\centering
\caption{Pitch span and synthesis quality on the LJSpeech test set. Default denotes the plan-first SFT model. We report the median span across sentences in semitones (st) and plot individual spans up to 18\,st. The dashed line marks the median for recorded speech.}
\label{tab:program-ablations}
\small
\setlength{\aboverulesep}{0pt}
\setlength{\belowrulesep}{0pt}
\setlength{\tabcolsep}{2pt}
\newcommand{\spandots}[1]{$\vcenter{\hbox{%
\includegraphics[page=#1,width=.5\linewidth]{figures/pitch-span-strips.pdf}}}$}
\setlength{\unitlength}{\dimexpr.5\linewidth*100/1325\relax}
\newcommand{\spantick}[1]{\put(\numexpr#1-5\relax,0){\makebox(0,0)[b]{\footnotesize #1}}}
\begin{tabular*}{\linewidth}{@{\extracolsep{\fill}}lrrrc@{}}
\toprule
\rule[-4.5pt]{0pt}{14pt}%
Model & WER (\%) $\downarrow$ & UTMOS $\uparrow$ & Span (st) & Pitch span distribution (st) \\
\midrule
Recorded speech & 1.59 & 4.37 & 10.73 & \spandots{1} \\
\midrule
Default & 1.34 & 4.47 & 9.42 & \spandots{2} \\
Phone-wise order & 1.38 & 4.47 & 9.00 & \spandots{3} \\
No word labels & 1.43 & 4.48 & 9.34 & \spandots{4} \\
Stress marks & 1.37 & 4.48 & 9.26 & \spandots{5} \\
Word-level pitch & 1.40 & 4.47 & 9.21 & \spandots{6} \\
\midrule
Default SFT + DPO & 1.74 & 4.47 & 11.17 & \spandots{8} \\
\bottomrule
\rule{0pt}{10pt}%
& & & & \begin{picture}(13.25,0)
  \spantick{6}\spantick{8}\spantick{10}\spantick{12}\spantick{14}\spantick{16}\spantick{18}
\end{picture} \\
\end{tabular*}
\end{table}

\subsection{Program Format and Supervision}
\label{sec:program-ablations}

The five SFT variants share the same backbone.
The default model plans timing and pitch for the full sentence before generating source and tract controls.
The phone-wise variant completes one phone at a time.

The remaining variants keep the default order.
One removes word labels from \texttt{phones} and \texttt{plan} while retaining the full prompt.
Another marks stress in \texttt{plan} with \texttt{>{}>}, using a four-semitone threshold on peak pitch relative to neighboring words.
The third adds each word's median pitch in Hz to \texttt{plan}, with a dash for missing values.

% All five SFT variants have smaller median pitch spans than the recordings. The default model comes closest to the recorded median.

\subsection{Preference Optimization}
\label{app:dpo}

We fine-tune the default SFT model with direct preference optimization (DPO, \citealp{rafailov2023direct}).
In each of 3,000 pairs, we prefer the prefix fitted to the recording over the SFT prediction for the same text.
Both prefixes end at the last token of \texttt{plan}.
We average log probability ratios relative to the frozen SFT model over phones, pauses, and the plan, excluding \texttt{constants}.
We retain supervised losses on the full preferred prefix and a separate batch of complete programs.
We train for 20 steps with DPO coefficient $\beta=40$ and warm up to a learning rate of $5\times10^{-6}$.

\begin{figure}[!htbp]
  \centering
  \includegraphics[width=\linewidth]{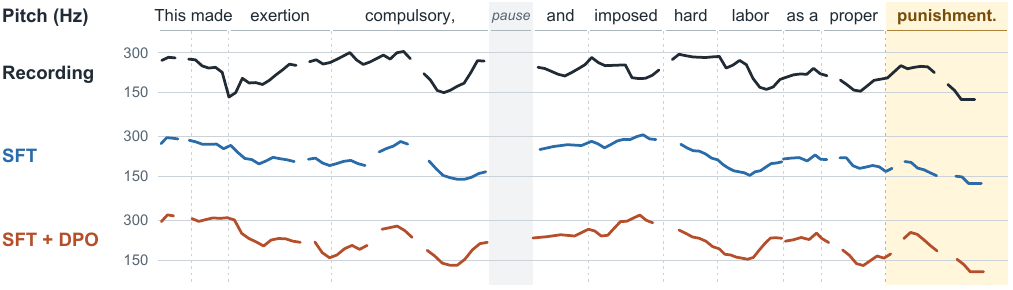}
  \caption{Word-aligned pitch contours for the recording and the two models. Yellow highlights \emph{punishment} and gray marks a pause.}
  \label{fig:pitch-contours}
\end{figure}

DPO increases the median pitch span from 9.42 to 11.17 semitones, slightly above the recorded median of 10.73, while WER rises from 1.34\% to 1.74\%.
The span widens for 97.5\% of test sentences but moves closer to the corresponding recorded span in only 57\% of cases.
In \cref{fig:pitch-contours}, the model trained with DPO more closely reproduces the speaker's sharp pitch rise on the stressed syllable of \emph{punishment}.

\section{Speech Editing}
\label{app:editing}

For each test sentence, we render the original SFT program and its edited versions with the same noise seed.
We estimate $f_0$ every 5\,ms with Praat over 50--600\,Hz.
On frames voiced in both versions, the measured pitch change in semitones is $\Delta h=12\log_2(f_0^{\rm edit}/f_0^{\rm base})$.

\paragraph{Pitch shifts.}
Let $P_m>0$ denote a pitch sample and $\mathcal I$ the set of indices selected for editing.
To shift pitch by $s$ semitones, we set $P'_m=2^{s/12}P_m$ for $m\in\mathcal I$ and leave the other samples unchanged.
Let $W_{tm}$ be the weight of $\log P_m$ in the interpolated log pitch at frame $t$ (\cref{ss:expand}).
Before rounding to the nearest Hz, the shift between the original and edited contours $f_0$ and $f'_0$ is
\begin{equation}
  \Delta h_t^{\rm prog}
  = 12\log_2\!\frac{f'_0(t)}{f_0(t)}
  = 12\sum_m W_{tm}\log_2\!\frac{P'_m}{P_m}
  = s\sum_{m\in\mathcal I} W_{tm}.
  \label{ss:edit-response}
\end{equation}
The shift is $s$ between consecutive edited samples and tapers linearly to zero at adjacent unedited samples (\cref{fig:edit-response}).
For global shifts, we edit every pitch sample and leave all other controls unchanged (\cref{tab:global-control}).

\begin{table}[!ht]
\centering
\begin{minipage}{.78\linewidth}
\centering\small
\caption{Global pitch shifts relative to unedited synthesis. The measured shift is the mean of the per-sentence medians. SIM-o uses the original recording as the reference.}
\label{tab:global-control}
\renewcommand{\arraystretch}{1.12}
\begin{tabular*}{\linewidth}{@{\extracolsep{\fill}}lrrr@{}}
\toprule
Target shift (st) & Measured shift (st) & WER (\%) $\downarrow$ & SIM-o $\uparrow$ \\
\midrule
$-6$ & $-6.003$ & 1.28 & 0.679 \\
$-3$ & $-3.001$ & 1.28 & 0.761 \\
$\phantom{+}0$ (unedited) & $\phantom{+}0.000$ & 1.34 & 0.810 \\
$+3$ & $+3.000$ & 1.25 & 0.773 \\
$+6$ & $+5.999$ & 1.34 & 0.688 \\
\bottomrule
\end{tabular*}
\end{minipage}
\end{table}

\paragraph{Local edits.}
For each sentence, we apply all three edits in \cref{tab:local-edits} to the same target word.
Inserting a pause shifts subsequent phone boundaries relative to the sampling grids, so we resample the controls after insertion.
We exclude the added silence and align frames by their relative positions within corresponding phones.

We measure $|\Delta h|$ over the entire target word, including unstressed syllables, and separately over frames more than 200\,ms from the word.
The margin accounts for interpolation and the renderer's temporal context.
For each region, we first average over jointly voiced frames within a sentence and then over sentences.